# Preparation and sintering behavior of ultra-low temperature sinterable Ag nanoparticles

*Weixuan Chen [a], Cuiwu Mo [a], Kaihan Zhong [a], Senpei Xie [a], Guofeng Lu [a], Kang Li [a], Weiwei Zhao [a,b]*

*[a] Sauvage Laboratory for Smart Materials, The School of Integrated Circuit, Harbin Institute of Technology, Shenzhen 518055, People’s Republic of China*

*[b] State Key Laboratory of Advanced Welding & Joining, Harbin Institute of Technology, Harbin 150001, People’s Republic of China*

**Abstract**: Low temperature sintering technology is becoming a key enabler for materials processing and advanced packaging, and its multiple low temperature densification mechanisms are delivering significant performance improvements and process innovations in the metallurgy, ceramics, and semiconductor industries. In this study, we employed the hydrothermal reduction method to reduce the silver carboxylate precursors with alkanolamine. Ag nanoparticles were synthesized with in-situ encapsulation of carboxylic acids, and a series of Ag nanoparticles with an average particle size ranging from 34.25 to 56.70 nm were obtained. The results showed that as the chain length of the carboxyl groups increased, the growth of Ag nanoparticles was inhibited, resulting in a gradual decrease in particle size. Subsequently, an ultra-low-temperature sintering printing paste was prepared, and conductive thin films with a volume resistivity as low as 7.14 $\mu\Omega\cdot cm$ were achieved at 140 ˚C. Moreover, the sintering behaviors and evolution process of Ag nanoparticles were studied. On the basis of scanning electron microscopy (SEM), simultaneous thermal analysis (STA), thickness and resistance measurement methods, we further revealed that the evolution of the microstructure was strongly correlated with variations in macroscopic physical properties, including mass, heat flow, thickness and volume resistivity.

**Key words**: Ag nanoparticle, hydrothermal, carboxylate, alkanolamine, sintering process, conductivity

# Text:

## Introduction

Low-temperature sintering refers to a process in which powder particles undergo atomic diffusion, neck formation, and eventual densification at temperatures significantly lower than those used in conventional sintering.[1] Ag nanoparticles exhibit excellent low-temperature processability and high electrical conductivity, making them widely used in flexible printed electronic[2], photovoltaic[3], semiconductor packaging[4], supercapacitor[5], thermoelectric module[6], and biomedical applications[7]. The advocated development directions in these fields are to reduce manufacturing energy consumption, enhance product performance, achieve compatibility with processes, and lower process temperatures. Therefore, there is a demand for metal pastes or inks with lower sintering temperatures and higher sintering activity. And in most cases, the sintering temperature and activity of filler-type metal pastes or inks are determined by the sintering activity of the metal particles within them. Wet chemical synthesis is one of the primary methods for producing Ag nanoparticles[8–11], involving a redox reaction in solvents such as water, where silver salts or silver complexes are reduced to silver nanoparticles using reducing agents and dispersants.

However, traditional wet chemical methods suffer from the drawback of residual capping agent[12–14], leading to issues such as high sintering residue content, reduced conductivity, and particle aggregation during application[15,16]. This leads to a contradiction between processing temperature and performance, especially in the field of flexible electronics. If the processing temperature is low, there will be more residual capping agent which has an adverse effect on the performance. Conversely, if the processing temperature is high, it may damage the flexible substrate.[17–20]

In some studies, hydrazine hydrate is used to synthesize Ag nanoparticles[21], but the physiological toxicity of hydrazine hydrate has been extensively studied.[22] On the contrary, carboxylates and short-chain amines have relatively low physiological toxicity and are suitable for large-scale industrial production in a green and environmentally friendly manner.[23–26]

Hydrothermal reduction is one type of wet chemical synthesis, which, due to its high-temperature and high-pressure reaction conditions, produces materials with high purity, good dispersion, uniformity, and controllable morphology[27–29]. However, in previous studies, macromolecular dispersants, such as polyvinyl pyrrolidone (PVP)[30,31], polyvinyl alcohol (PVA)[32] and polyacrylic acid (PAA)[33,34], were used in the hydrothermal method, and their decomposition temperature was too high (>300˚C), which limited the sintering of nano-silver particles under ultra-low temperature conditions[30,31,34–36]. Using silver carboxylate as the precursor and reducing it with an amine compound can effectively avoid the use of macromolecular dispersants.[23–26]

Ag and other crystalline materials are densified through three processes such as grain boundary diffusion, lattice diffusion, and viscous flow.[37–39] However, the three processes are overlapping and similar to three overlapping stages: surface atomic diffusion, densification and sintering after pore isolation.[38] For silver particles at the sub-micron level, the temperature at which the sintering neck forms is around 250˚C, and the majority of the densification process is completed before reaching 500˚C[40,41]. During the sintering process, there is a simultaneous increase in the size of the silver grains at the microscopic level, a reduction in the roughness of the film, as well as change in weight and resistivity at the macroscopic level.[27,42,43]

This study proposed a strategy employing hydrothermal reduction, using alkanolamines to reduce silver carboxylate precursors and simultaneously achieved in-situ encapsulation by carboxylic acid. The shorter-chain-length carboxylic acids were adopted for preparation, making it easier to remove the coating layer on Ag nanoparticles during processing and thereby improving the electrical properties of thin films. This approach enabled the preparation of a series of Ag nanoparticles with high purity and excellent dispersion. The synthesized nanoparticles were applied in printed conductive films, and their sintering behavior at different temperatures was analyzed through scanning electron microscopy (SEM), simultaneous thermal analysis (STA), thickness and resistivity measurements.

# Preparation

## Preparation of Silver Carboxylates

The preparation process of silver carboxylate precursor was as follows: 200 mL of deionized water (from water purifier, resistance≥18 MΩ·cm), and 30 mmol of sodium carboxylates, comprising sodium hexanoate ($C_5H_{11}COONa$, Macklin, 99%), sodium octanoate ($C_7H_{15}COONa$, Macklin, 99%), and sodium decanoate ($C_9H_{19}COONa$, Macklin, 98%), was added into beakers. Then they were stirred magnetically at 500 rpm for 10 minutes. Subsequently, 100 mL of deionized water containing 24 mmol of silver nitrate ($AgNO_3$, Sinopharm, AR) was dissolved by magnetic stirring, and added this solution to sodium carboxylates. The schematic 1 shows the preparation of silver carboxylates. The mixture was stirred continuously at the same speed for another 10 minutes. After standing to allow precipitation, products were washed three times with deionized water and once with anhydrous ethanol ($CH_3CH_2OH$, Sinopharm, AR). Finally, solid precipitation was filtered by vacuum and dried in a 40˚C oven under dark conditions for 6 hours to obtain the silver carboxylate precursors. All products were white powdery solids with a yield exceeding 95%.

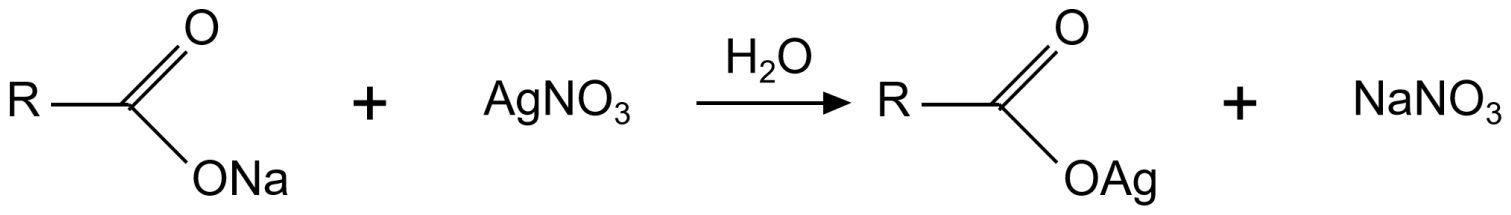

Schematic 1 Preparation of silver carboxylates.

## Hydrothermal Reduction of Ag Nanoparticles

The process of obtaining Ag nanoparticles through hydrothermal reduction was as follows: 40 mL of deionized water, 20 mmol of silver carboxylate precursors (including three types: silver hexanoate, silver octanoate, and silver decanoate, labeled as AgC6, AgC8, and AgC10), 25 mmol of alkanolamine as reductant, including monoethanolamine ($HOCH_2CH_2NH_2$, MEA, Macklin, 99%), diethanolamine ($(HOCH_2CH_2)_2NH$, DEA, Macklin, 99%), and triethanolamine ($(HOCH_2CH_2)_3N$, TEA, Macklin, 99%) were added into teflon inner liners while stirring at a speed of 500 rpm for 30 minutes. Then, Teflon inner liners with reactive material were put into hydrothermal reactors and kept in an oven at 120˚C for 2 hours. After cooling, the products were washed three times with anhydrous ethanol. Ag nanoparticles were stored in anhydrous ethanol at 4˚C for later use. The Ag nanoparticle samples were labeled as follows: AgC6+MEA is sample A1, AgC6+DEA is sample A2, AgC6+TEA is sample A3, AgC8+MEA is sample B1, AgC8+DEA is sample B2, AgC8+TEA is sample B3, AgC10+MEA is sample C1, AgC10+DEA is sample C2, AgC10+TEA is sample C3. Additionally, we labeled A1, A2 and A3 as Group A, and labeled A1, B1 and C1 as Group 1; Group B, Group C, Group 2 and Group 3 followed a similar naming convention as the previous ones.

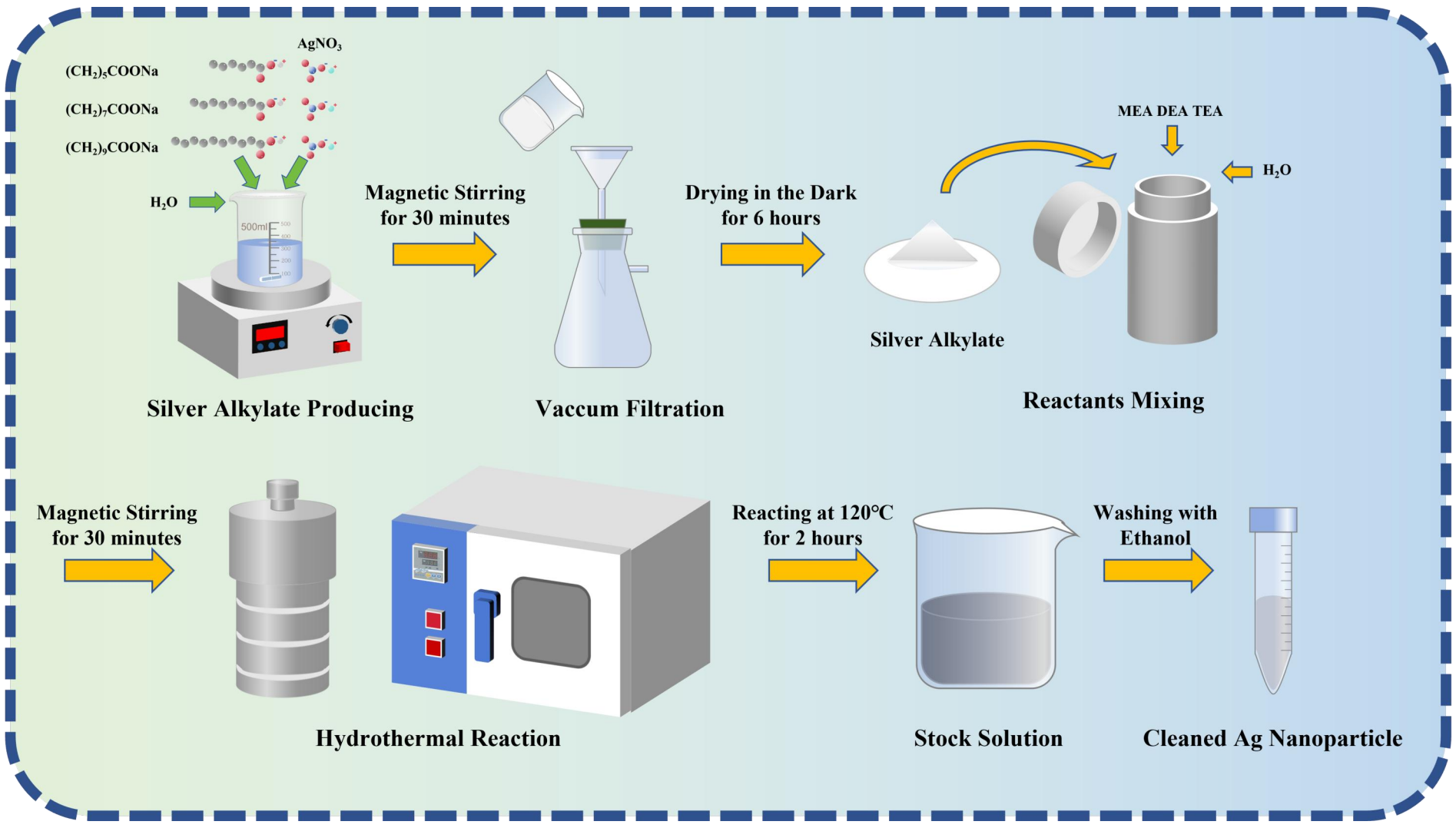

Figure 1 Preparation of the Ag nanoparticles.

## Preparation of Silver Paste and Conductive Thin Films

The process of preparing silver pastes with silver nanoparticles was as follows: 4 g of silver particles in a wet state (with a silver content of 60-70%) were taken, and 0.8 g of ethylene glycol butyl ether (Macklin, AR, boiling point 171˚C) was added. Then centrifuged under vacuum ($\leq$ 1 kPa) for 10 minutes at a vacuum degree of 1 kPa or lower to prepare the pastes. Pastes were stored at 4˚C for later use.

The process of preparing the conductive thin films by coating with the pastes and printing was as follows: on a 100 μm thick PET film, three 1 cm gaps were formed by spacing with heat-resistant adhesive tapes, and the 50 μm side of the film applicator was used to apply the printed pastes, meaning that the width of thin film was 1 cm ($w$=1 cm) and the initial thickness of thin film was 50 μm ($t_0$=50 μm). Thin films were baked in a preheated oven at a certain temperature for 15 minutes (take temperature points at 60-200˚C at 20˚C intervals). After the thin films had been baked and cooled to room temperature, they were measured for line resistance ($R$) with a resistance tester. The spacing of the resistance test clips was maintained at 10 cm to determine the length of the measured film ($l$=10 cm). The thickness ($t$) was measured to calculate the volume resistivity ($\rho$) of the silver film. And Equation 1 shows the formula for calculating volume resistivity.

$$\rho = R\frac{w \cdot t}{l}$$ ***Eq.* 1**

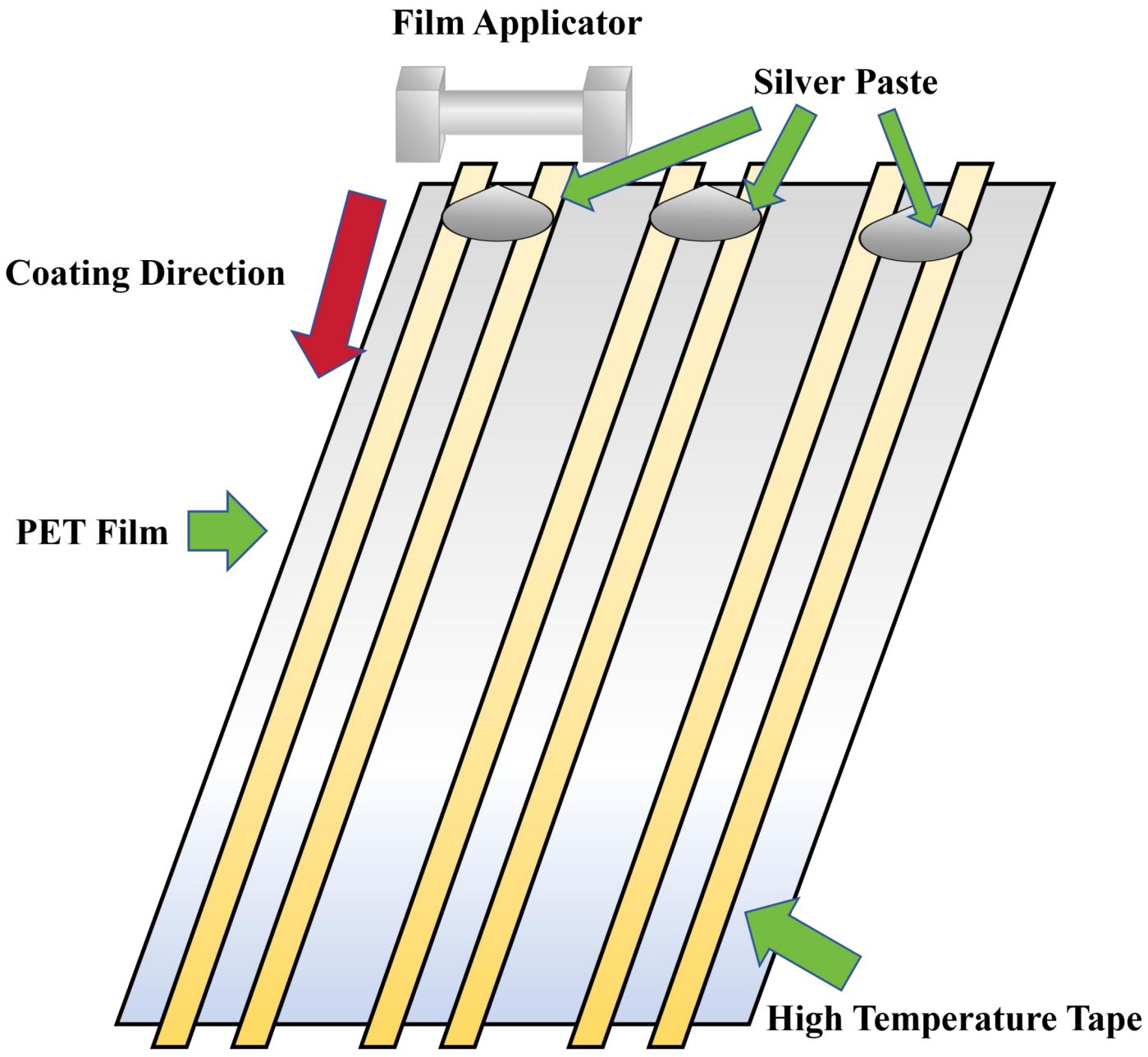

Figure 2 Schematic of printing silver paste.

### Instrumentation

Scanning electron microscope (SEM) images were captured by Tescan® Clara at 5 keV.

Transmission electron microscope (TEM) images were captured by JEOL® JEM-3200FS at 300 keV.

Fourier transform infrared spectroscopy (FTIR) data was collected by Thermo Scientific® Nicolet iN10 from 4000 $cm^{-1}$ to 400 $cm^{-1}$ in ATR (Attenuated Total Reflection) mode.

X-ray diffraction (XRD) data was collected by Rigaku® SmartLab SE with $Cu_{K\alpha}$ radiation(1.5406Å). And the testing range for silver carboxylates was 2~90˚, while that for Ag nanoparticles was 10~90˚.

X-ray photoelectron spectroscopy (XPS) data was collected by Thermo Scientific® K-Alpha with $Al_{K\alpha}$ radiation(1486.6 eV). And $C_{1s}$ peak(284.80 eV) was used to perform charge correction as the energy standard.[44]

Simultaneous Thermal Analysis (STA) data was collected by Netzsch® STA 449 F9 from 30˚C to 300˚C at 10˚C/min.

Resistance data was collected by Rek® RK2511N.

Thickness data was collected by Mitutoyo® 7313A.

Paste preparation was carried out with Sinomix® S600RV.

Conductive thin films were baked in Yiheng® DHG-9075A.

## Results and Discussions

The SEM images of silver carboxylates are shown in Figure 3. All three compounds appear as white powders, shown in Figure S1. However, AgC6 readily decomposed under light exposure, turning slightly reddish-brown, while AgC8 and AgC10 first turned yellow and then brown under prolonged light exposure. This indicated that shorter alkyl chains facilitate easier release of silver ions, making the corresponding silver carboxylates more prone to decomposition. The microstructure of AgC6 display broad plate-like structures, AgC8 display fine rod-like morphology, and AgC10 display a mixed morphology of rods and flakes. These shapes arise from magnetic stirring and the viscoplasticity of the solid silver carboxylates.

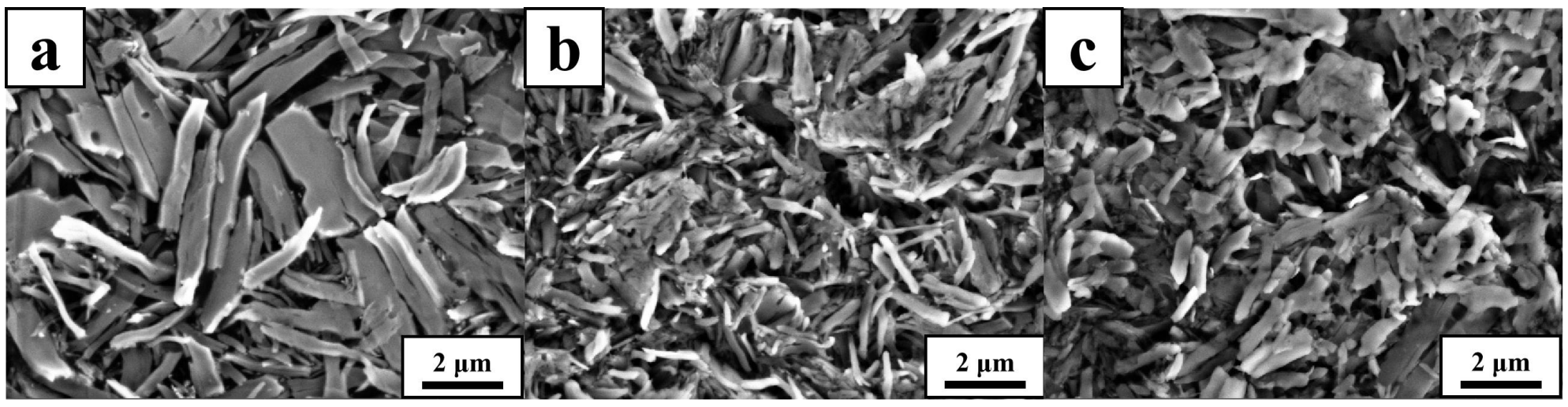

Figure 3 SEM images of the silver carboxylates.

(a) AgC6(Silver Hexanoate), (b) AgC8(Silver Octanoate), (c) AgC10(Silver Decanoate).

From the FTIR spectra in Figure 4, a weak broad peak in AgC10 appears near 3430 $cm^{-1}$ ($\upsilon$(O-H)), which demonstrates the surface of the long-chain sample is enriched with the acidic soap phase formed by the hydrolysis of residual sodium carboxylate and $CO_2$ acidification, as well as the accompanying adsorbed water. Moreover, there is a weak peak in AgC10 at 1640 $cm^{-1}$, corresponding to scissoring vibration of O-H-O ($\delta$(O-H-O)) from absorbed water. Methylene and methyl groups’ stretching vibration peaks ($\nu(CH_2)$ / $\nu(CH_3)$) appear between 3000 and 2800 $cm^{-1}$, while the peak at 1470 $cm^{-1}$ corresponds to their scissoring vibration ($\delta(CH_2)$). The peaks at 1510 $cm^{-1}$ correspond to the asymmetric stretching vibrations of carboxylate ions ($\upsilon_{as}(COO^-)$), and the peak at 1410 $cm^{-1}$ represents the symmetric stretching vibration ($\upsilon_s(COO^-)$). The frequency difference $\Delta\nu(COO^-) \approx 100$ $cm^{-1}$, which indicates a bidentate coordination (dimer) between carboxylate ions ($RCOO^-$) and silver ions($Ag^+$). This dimer is formed by the connection of an octatomic ring composed of carboxyl and silver ions.[26,45,46] However, the presence of extensive intermolecular interactions in the vicinity of the carboxyl group causes a discrepancy between the predicted value and the actual value of silver carboxylates, which leads to $\Delta\nu(COO^-)$ being less than the predicted range of bridge bidentate(>140 $cm^{-1}$).[26,46] The progression of regularly spaced narrow bands, between 1340~1180 $cm^{-1}$, are the twisting-rocking ($\tau$-$\rho(CH_2)$) and wagging vibrations ($\omega(CH_2)$) of methylene groups.[46] And there is a coupling area of rocking vibration of methylene groups ($\rho(CH_2)$) within the range of 1020~700 $cm^{-1}$, which corresponds to twisting-rocking vibrations of methylene groups ($\tau$-$\rho(CH_2)$). The presence of two specific infrared absorption bands indicates that the silver carboxylates have a certain periodic structure. Detailed peak position information is provided in Table S1.[46,26,47–49]

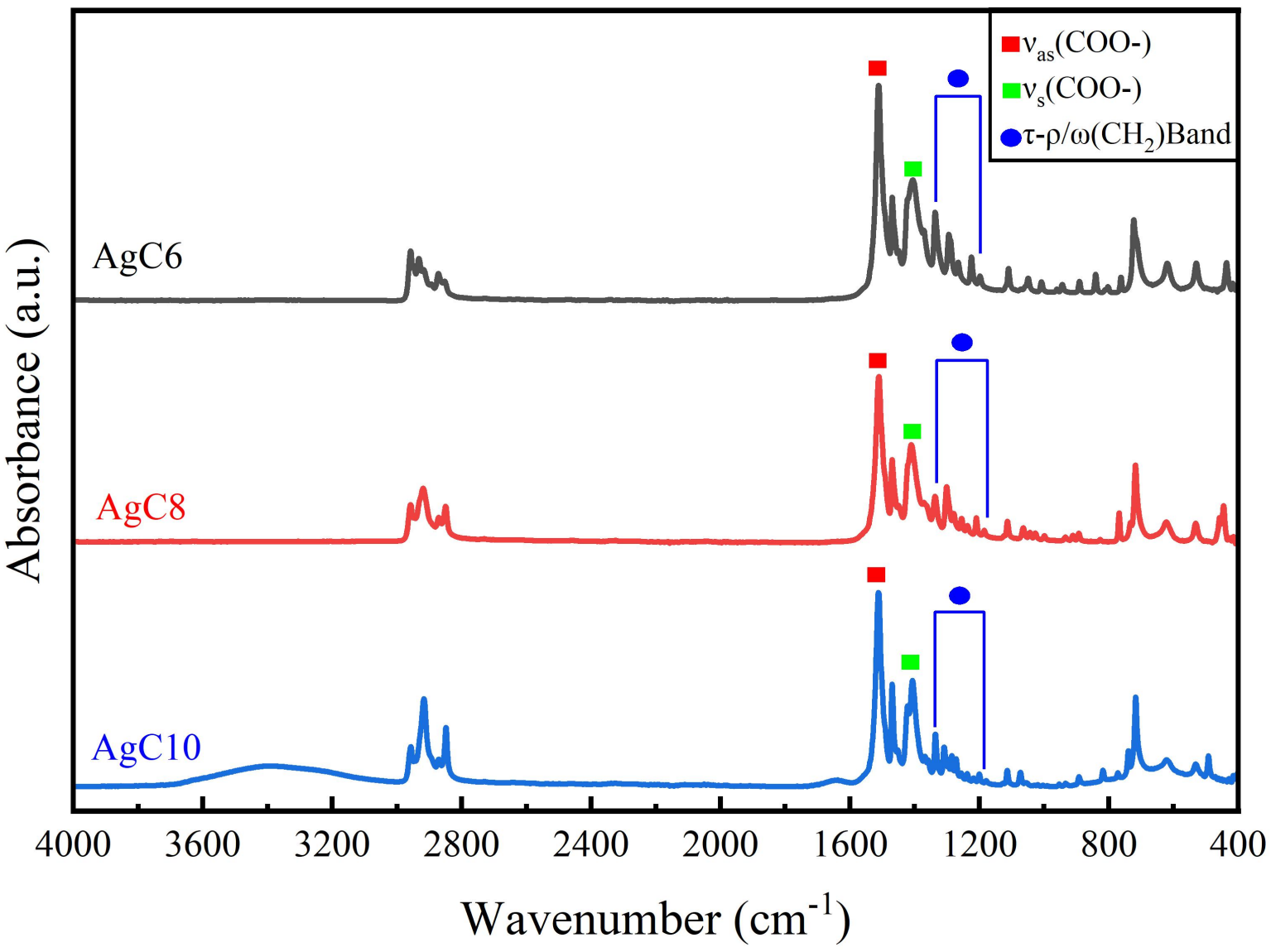

Figure 4 FTIR spectra of the silver carboxylates.

Figure 5 shows the XRD pattern of the silver carboxylates, and detailed peak position information is provided in Table S2. It indicates that they have a certain periodic structure and their orderliness increases as the chain length increases. Moreover, the XRD results demonstrate the layer structure of silver carboxylates, and the intensity of side chain reflections ($20^\circ<2\theta<25^\circ$) is very low or no reflections are observed, which is different from silver carboxylates with longer alkyl chains, such as silver behenate ($C_{21}H_{43}COOAg$).[46,50,51] Detailed XRD peak positions and assignments are provided in Table S2.

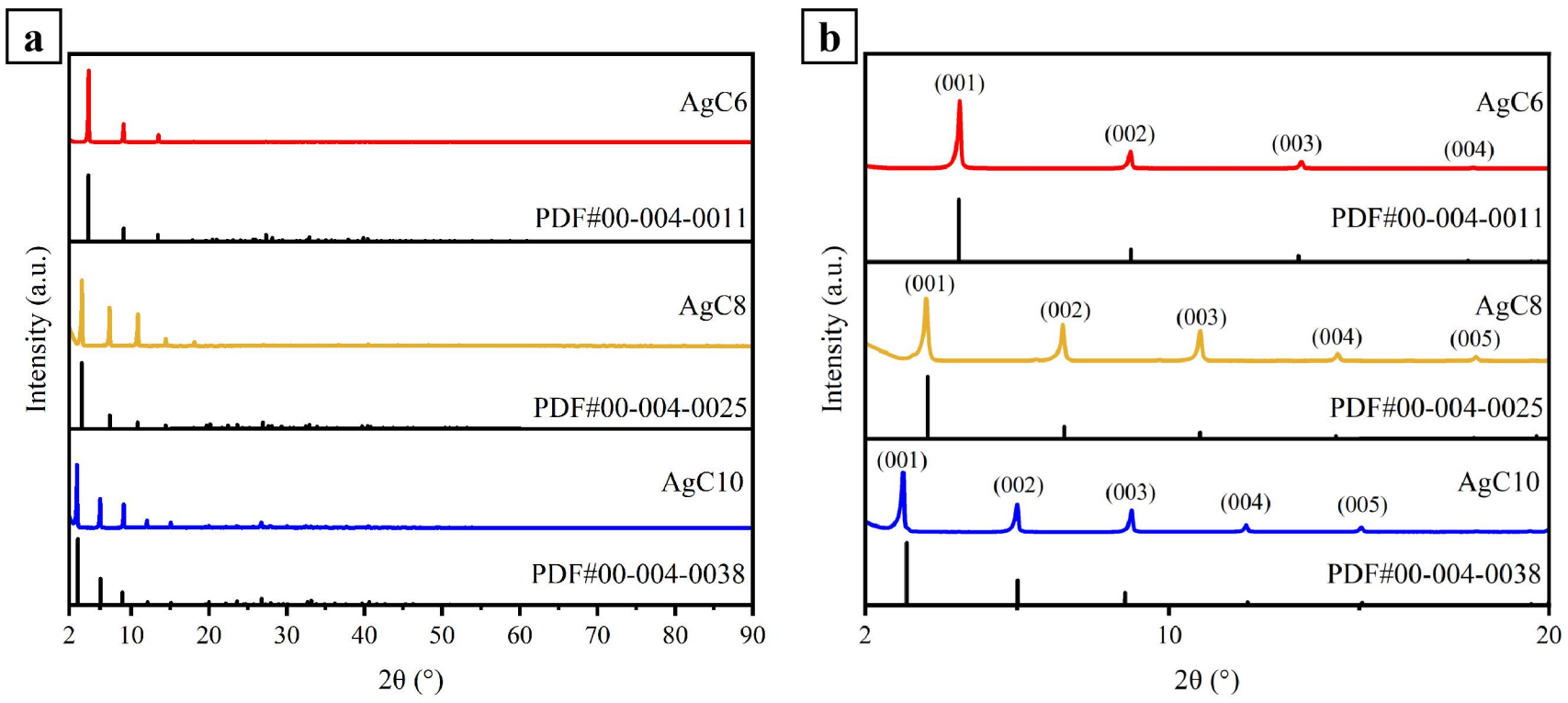

Figure 5 XRD pattern of the silver carboxylates and standard cards (a) 2-90˚, (b) 2-20˚.

As shown in Figure 6 and Figure S2, the XPS $C_{1s}$ spectrum of the silver carboxylate precursor exhibits characteristic peaks for skeletal carbon and carboxyl carbon at 284.80 eV and 288.20/288.30 eV, respectively, and the proportion of carboxyl carbon indeed decreases with increasing carbon chain length. The $O_{1s}$ spectrum contains signals from carboxyl oxygen and a small amount of hydroxyl groups or carbon-oxygen single bonds from organic contaminants. The $Ag_{3d}$ spectrum displays typical features of silver, such as a peak separation of 6 eV, equal full width at half maximum (FWHM) for both peaks, and an area ratio consistent with 2:3, indicating that the carboxylate anion binds to silver ions exclusively in one state—namely, bidentate coordination between $RCOO^-$ and $Ag^+$. Additionally, the presence of minor hydroxyl oxygen suggests that a small amount of free carboxylic acid remains in the precursor, originating from a slight excess of carboxylate salt used in the reaction. Detailed XPS spectra of silver carboxylates are provided in Figure S2.

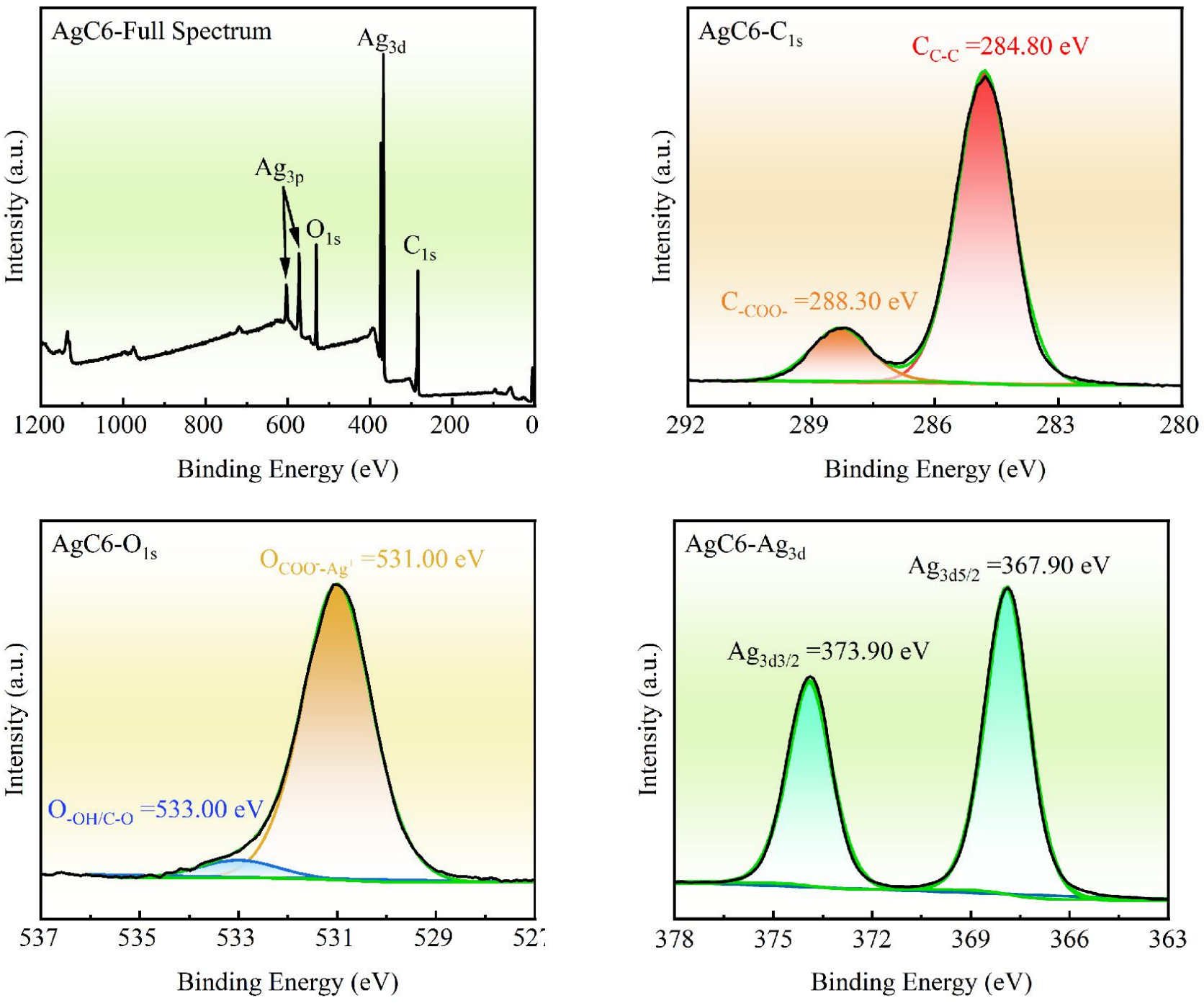

Figure 6, XPS spectra of AgC6, one of the silver carboxylates.

The solubility of silver carboxylates in water is extremely low.[52] Therefore, the key step is to combine alkanolamines and silver carboxylates and make them react in the liquid phase. As shown in Schematic 2, at the beginning the structure of silver carboxylate was a dimer with an octatomic ring; as alkanolamines were added, silver carboxylate formed a coordination complex; then through a heating reaction, free silver atoms were generated. These silver atoms aggregated to form clusters or small-sized nano-silver particles, and were in-situ coated with the corresponding carboxylic acid molecules. Finally, the particles grew to form Ag nanoparticles and a small portion formed sub-micron Ag particles.

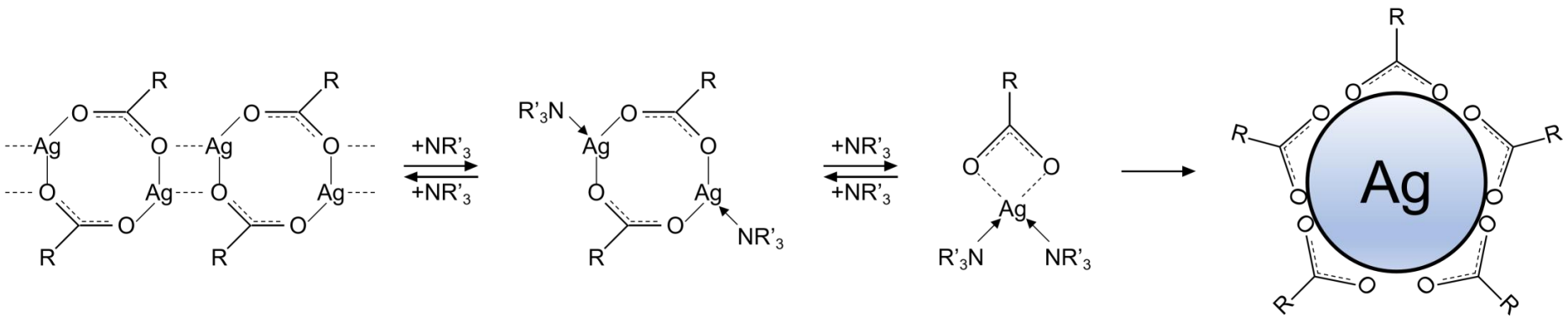

Schematic 2 Preparation of Ag nanoparticles.

The SEM image of Ag nanoparticles is shown in Figure 7. As the alkyl chain of silver carboxylates increases, the concentration of dissociated silver ions in the reaction process decreases, resulting in a certain degree of reduction in the supersaturation of silver particle nucleation, which limits the growth of silver particles. On the other hand, the coating effect of carboxylic acid molecules on Ag nanoparticles strengthened, and the steric hindrance effect increased, thereby causing the average size of the silver particles to decrease. However, it should be noted that Group A showed a significant size variation. While Groups B and C had a more uniform distribution than Group A, indicating that the in-situ coating of hexanoic acid on Ag nanoparticles of Group A had a higher proportion of desorption, resulting in a few particles growing larger, and at the same time, through Ostwald ripening, the reduced silver atoms were contested, causing the small particles to disappear and the large particles to grow. In contrast, carboxylic acid of Groups B and C, namely octanoic and decanoic acid, had a tighter binding with the silver particles, restricting the growth of Ag nanoparticles and making the particle size more uniform.

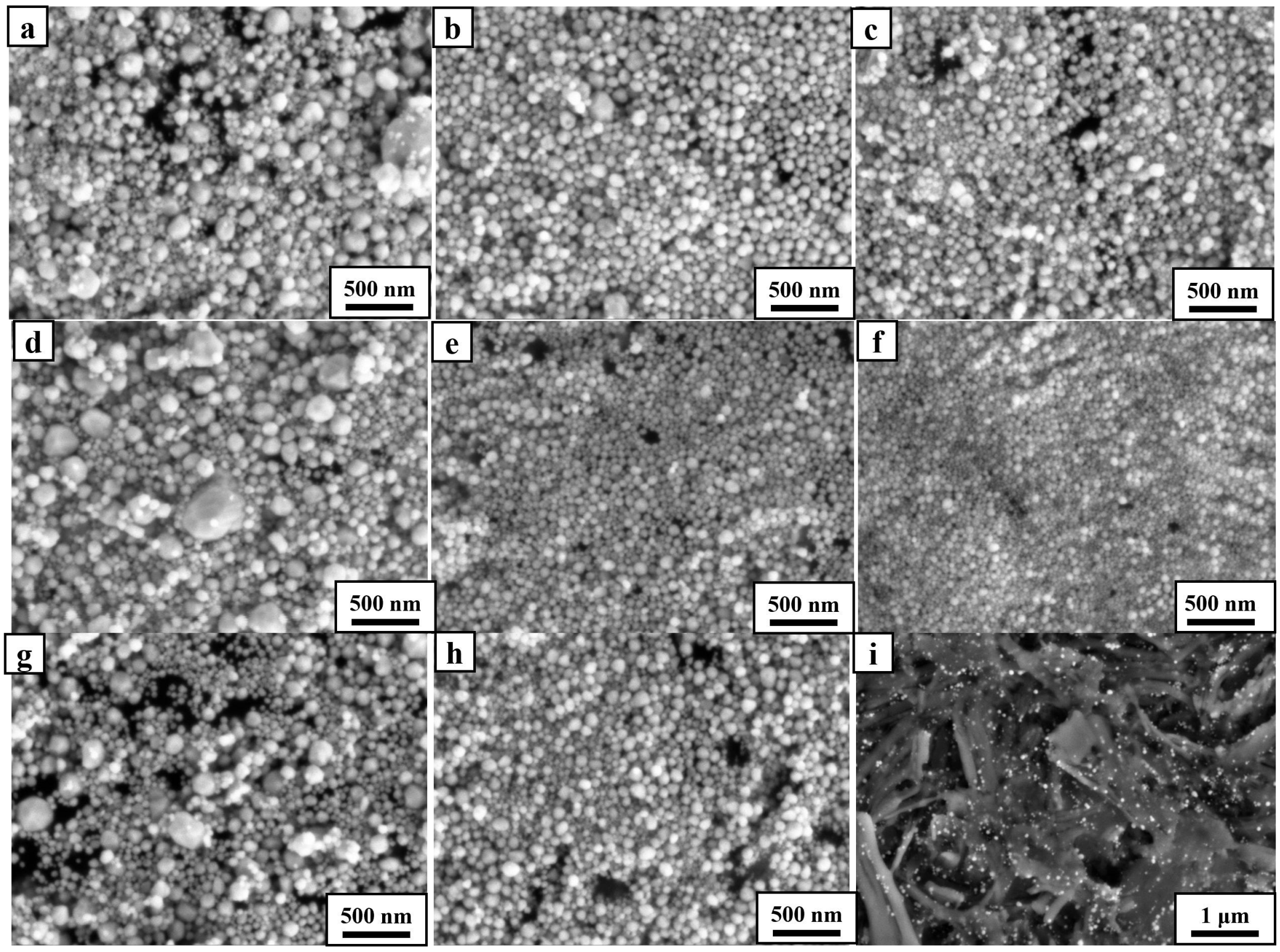

Figure 7 SEM images of the Ag nanoparticles

(a) A1, (b) B1, (c) C1, (d) A2, (e) B2, (f) C2, (g) A3, (h) B3, (i) C3.

From Figure 8, it can also be proved that the average sizes of Ag nanoparticles decrease as the alkyl chain of silver carboxylates increases, which demonstrates the regulatory effect of the alkyl chain on the Ag nanoparticles average size. Except for Sample A1, there is a trend that the more branches the reductant has, the smaller the Ag nanoparticles average size becomes, which proves the regulatory effect of the reductants, alkanolamines, on the size. This is attributed to the weaker coordination of the alkanolamines with more branches to the Ag nanoparticles during the growth process.[24,25] Additonally, the reason why the average particle size of A1 is lower than that of A2 and A3 is that the regulatory effects of the hexanoic acid groups on the Ag nanoparticles were relatively weak, and the monoethanolamine (MEA) is the most capable of forming complexes with silver ions and reducing silver atoms. As a result, during the growth process, some particles grew preferentially, and the particle size distribution became wider. This is reflected in the larger span and the higher standard deviation (SD) of particle size distribution of A1 than those of A2 and A3, which shows in table S3. Detailed Ag nanoparticle size distribution statistics and histograms are provided in table S3 and Figure S3.

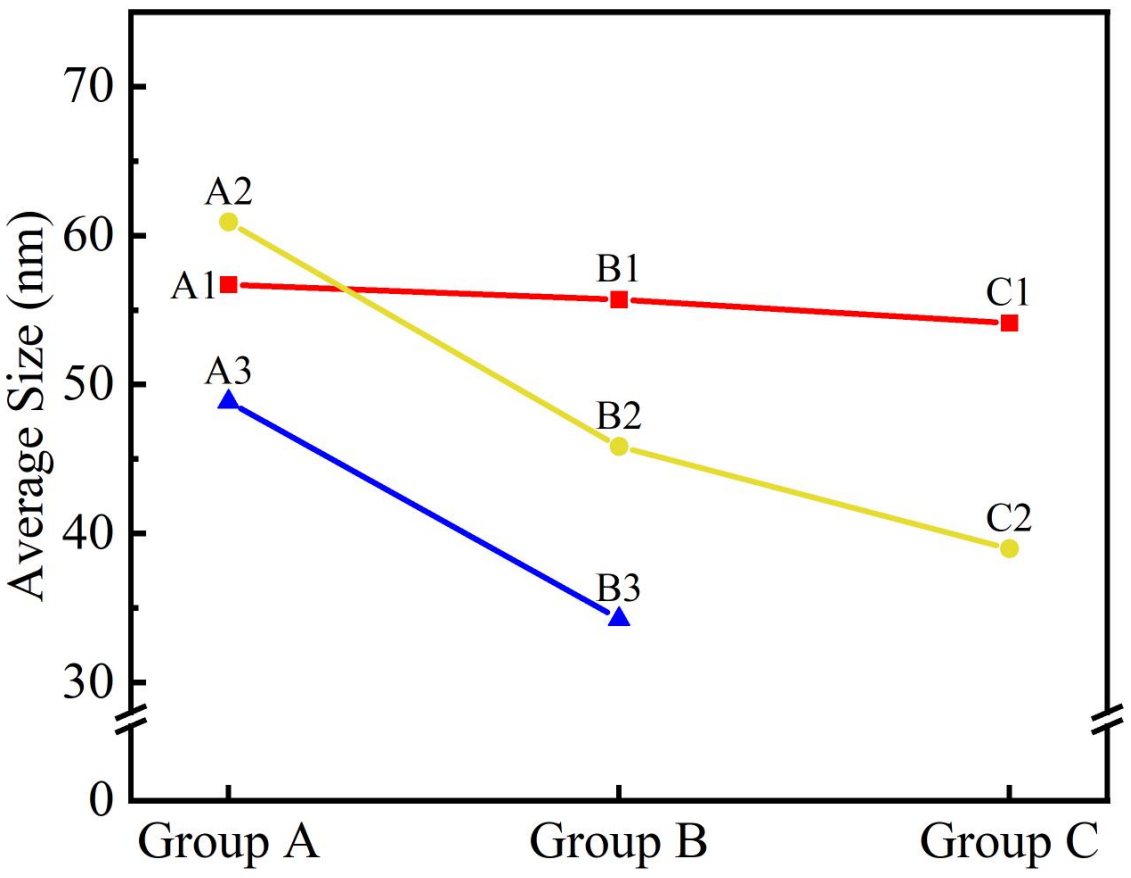

Figure 8 Average size comparison of Ag nanoparticles.

XRD patterns of Ag nanoparticles are shown in Figure 9(a). It shows the characteristic (111), (200), (220), (311) and (222) planes of face-centered cubic silver (FCC). In the range of 10-20˚, there are some weak or broad shoulder peaks corresponded to residual silver carboxylates or in-situ coating on Ag nanoparticles. From the calculate grain size with Scherrer equation, shown in Figure 9(b), it could be found that the effect of different length of alkyl chains and different alkanolamines on grain size is similar to that on the average size of Ag nanoparticles. Detailed XRD peak positions and assignments of Ag nanoparticles are provided in Table S4.

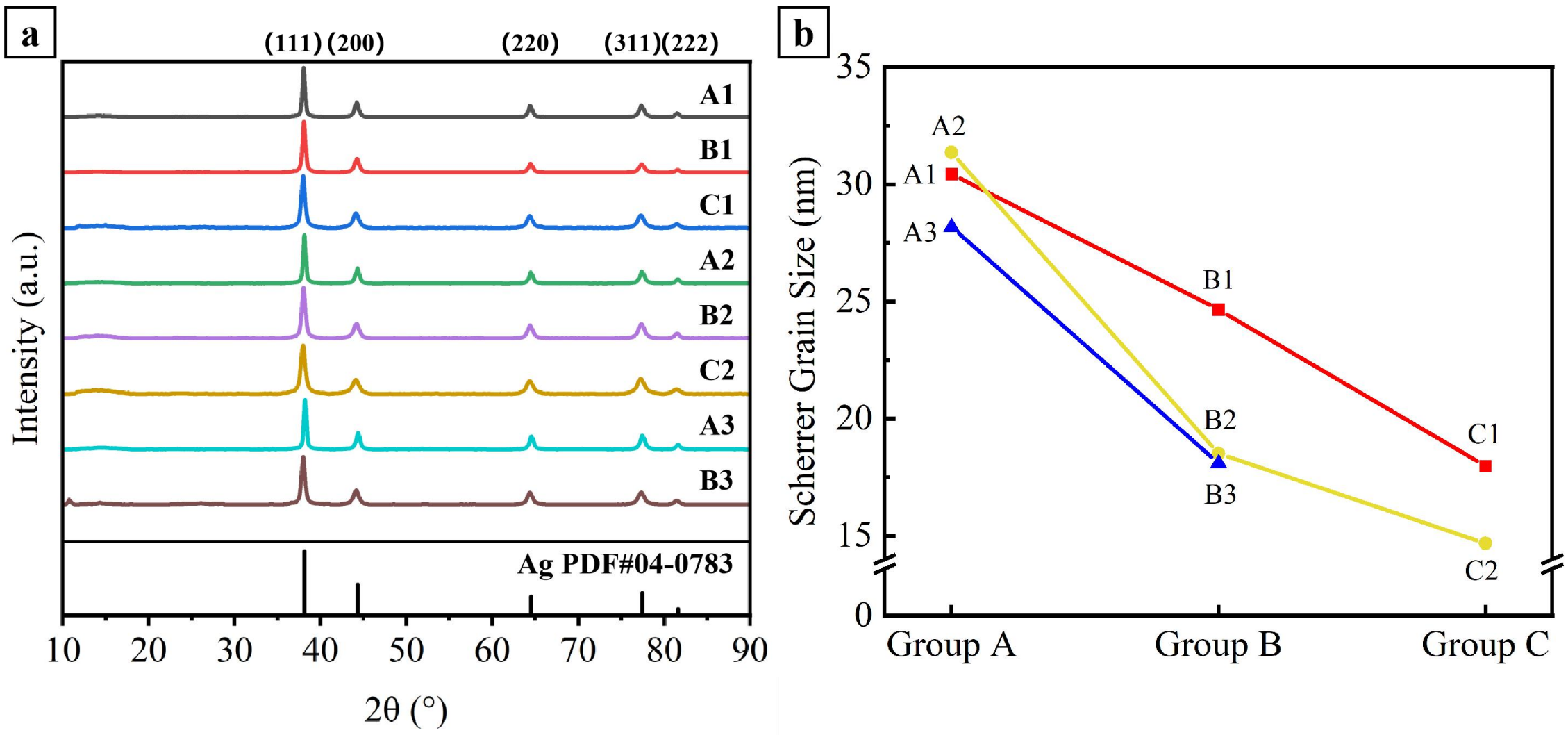

Figure 9 (a) XRD patterns of Ag nanoparticles and standard card, (b) Scherrer grain size calculated from XRD data.

From the FTIR spectra in Figure 10, a broad peak appears near 3430 $cm^{-1}$ and results from stretching vibrations of hydroxyl groups ($\nu$(O-H)) of absorbed water. Methylene and methyl groups’ stretching vibration peaks ($\nu(CH_2)$ / $\nu(CH_3)$) appear at 2920 and 2850 $cm^{-1}$. The scissoring vibration of absorbed water ($\delta$(O-H-O)) results in a weak absorbance peak at 1630 $cm^{-1}$. The peak at 1560 $cm^{-1}$ corresponds to the asymmetric stretching vibrations of carboxylate ions ($\nu_{as}(COO^{-})$), and the peak at 1410 $cm^{-1}$ represents the symmetric stretching vibration ( $\nu$ s(COO-)). The frequency difference $\Delta\nu \approx 150$ $cm^{-1}$ indicates a higher proportion of bidentate coordination between carboxylate ions and silver ions. Furthermore, no broad peak representing the stretching vibration of the hydroxyl group in carboxylic acids ($\nu$(O-H of carboxylic acid)) is observed in the range of 3300~2500 $cm^{-1}$, and there is no C-O stretching vibration ($\nu$(C-O)) in the range of 1320~1210 $cm^{-1}$, nor is there a characteristic peak for the O-H bending vibration ($\gamma$(O-H)) in the range of 950~910 $cm^{-1}$.[49,53] This indicates that the carboxyl groups are mainly present on the surface of the silver nanoparticles in a bidentate coordinated form, without free carboxyl groups. Detailed peak position information is provided in Table S5.[46,26,47–49]

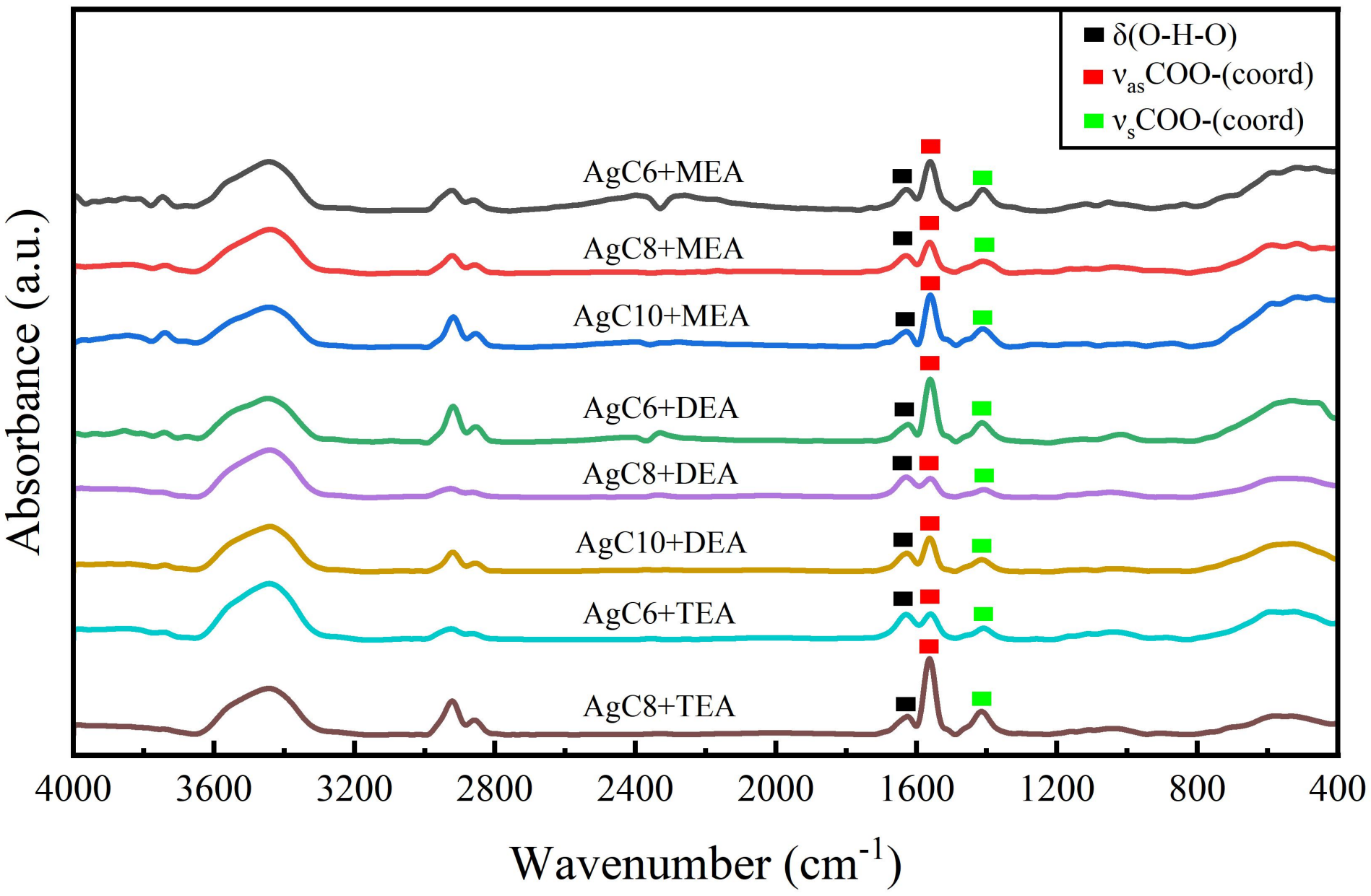

Figure 10 FTIR spectra of the Ag nanoparticles.

The XPS spectra of eight samples (A1-A3, B1-B3, C1, C2) are shown in Figure S4 as a full version, and Figure 11 is a typical example. As shown in Figure 11 and Figure S4, the $C_{1s}$ peak of Ag nanoparticles still exhibits distinct features of skeletal carbon and carboxyl carbon, indicating the presence of in-situ carboxylic acid encapsulation. Moreover, due to the coordination effect of silver, the degenerate carboxyl carbon peak (288.20/288.30 eV) in the silver carboxylate precursor splits into a carbon-oxygen single bond peak (286.20 eV) and a carbon-oxygen double bond peak (287.60 eV). And carbonate from original contaminants gives rise to the peak at 289.00 eV. The $O_{1s}$ peak simultaneously shows three chemical states of oxygen: oxygen atoms within the silver lattice from the surface of silver oxide (530.42-531.01 eV), carboxyl oxygen coordinated with silver (531.98-532.21 eV), and oxygen atoms from hydroxyl groups or carbon-oxygen single bonds (533.42-534.01 eV). The first type of oxygen demonstrates that there is an uncoated surface layer being slightly oxidized during the reaction, but the amount is so small that it is below the detection limit of XRD; the second originates from the in-situ encapsulation process of carboxylic acids on the silver surface; and the third may come from original contaminants or adsorbed water. The $Ag_{3d}$ peaks remain consistent with typical characteristics of silver, such as peak position difference, FWHM, and area ratio. The range of the $Ag_{3d5/2}$ peak is between 368.13 and 368.48 eV, and a pair of companion peaks with $\Delta=+3.56$ eV has appeared, which is attributed to the loss peak of plasmons in silver. The observed trend in $Ag_{3d}$ peak FWHM follows Group A < Group B < Group C, which arises because longer carbon chains lead to more crowded arrangements and complex spatial configurations of carboxylic acid molecules on the silver surface, creating subtle differences in chemical environments and thus causing peak broadening. Additionally, as seen in Figure S4, slight split in $Ag_{3d}$ peak shapes of group B and C is observed due to coordination between carboxyl groups and Ag nanoparticles, which shows the positive correlation between the length of the carboxylic acid chain and the strength of coordination.

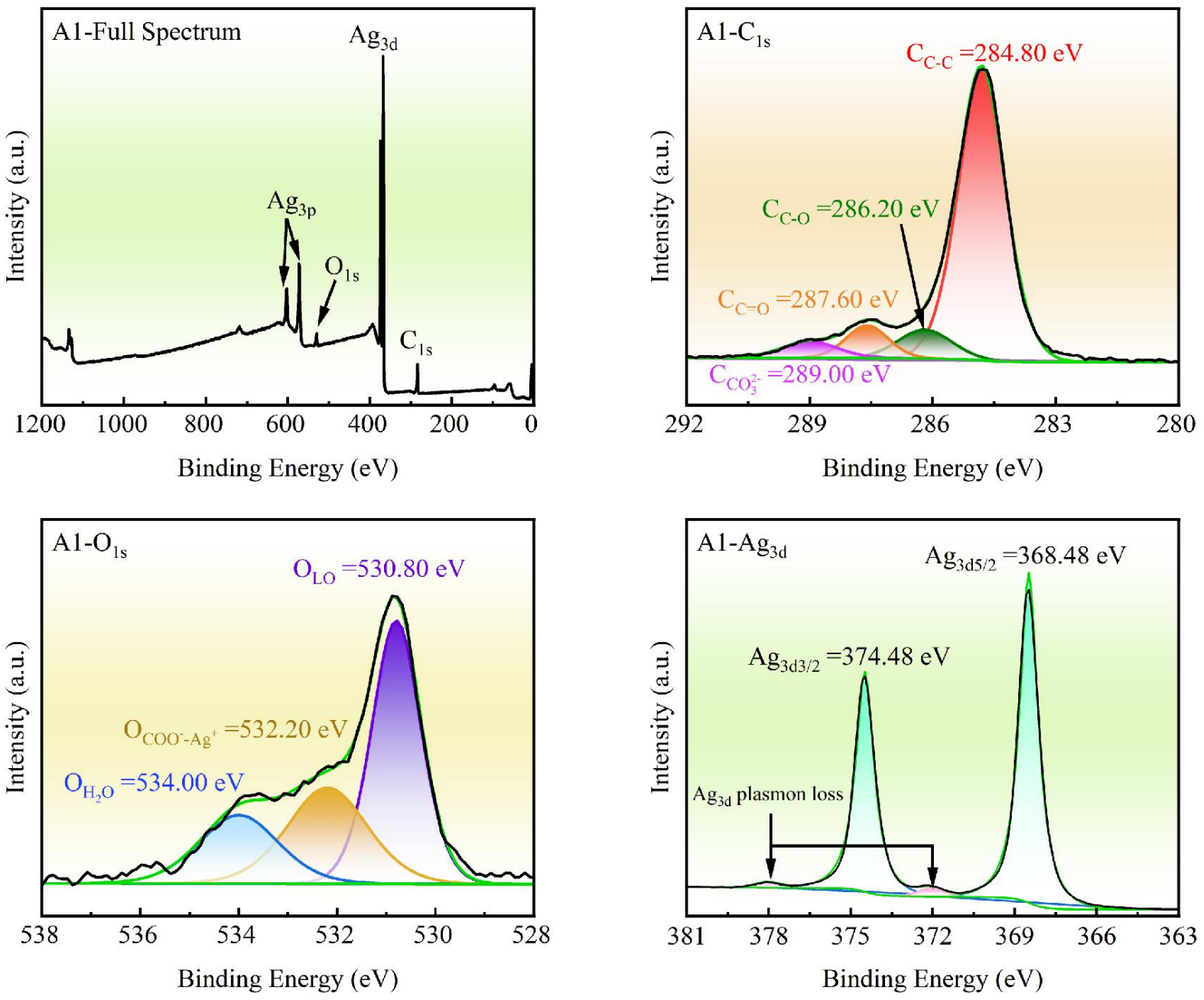

Figure 11 XPS spectra of sample A1.

Given that the dispersion of Group 2 was the best, further analysis of this group was conducted using transmission electron microscopy. It can be observed from Figure 12 that the particles have a distinct organic coating layer, and Ag nanoparticles had a typical five-fold twinned structure and sphere-like morphology. Additionally, the size variation in the sample A2 and the trend of the average particle size decreasing with the increase of the alkyl chain can also be analyzed. In the synthesis of metallic nanoparticles, crystallization usually occurs with the formation of icosahedral and decahedral morphologies, which results from the lowest surface energy being {111} crystal plane.[54,55]. At the crystal cluster stage, silver atoms are arranged in tetrahedrons formed by the {111} planes. The dihedral angle of the regular tetrahedron is 70.53˚. When five such tetrahedrons are arranged with a common vertex, the angle around the vertex is $5 \times 70.53^\circ = 352.65^\circ \approx 360^\circ$. However, the five-fold rotational symmetry is incompatible with the translational periodicity of the crystal; namely, the tetrahedral unit cannot seamlessly fill the whole space. The gaps can only be filled by uniform or uneven elastic strains, disclination-type defects, dislocations, and lattice distortions.[56] Since $360^\circ-352.65^\circ=7.35^\circ$, the nanoparticles formed by the decahedron or icosahedron have a $7.35^\circ$ gap. Usually, there are a few $\{110\}\{211\}$ planes exposed, and with the size of nanoparticle increasing, this phenomenon is more obvious, which can be corroborated with the stack fault peak appearing in sample A2 of Figure 13(d). From the perspective of free energy, the free energy of nanoparticles includes surface energy and strain energy and nanoparticles inherently possess the strain energy from the gaps of five-fold twinned structure. Nevertheless, smaller nanoparticles have larger surface area, and the surface energy dominates in free energy. Therefore, in a small scale, multiple twinned particles (MTP) are more stable than the face-centered cubic (FCC) single crystal[57], which is manifested as five-fold twinning in this work.

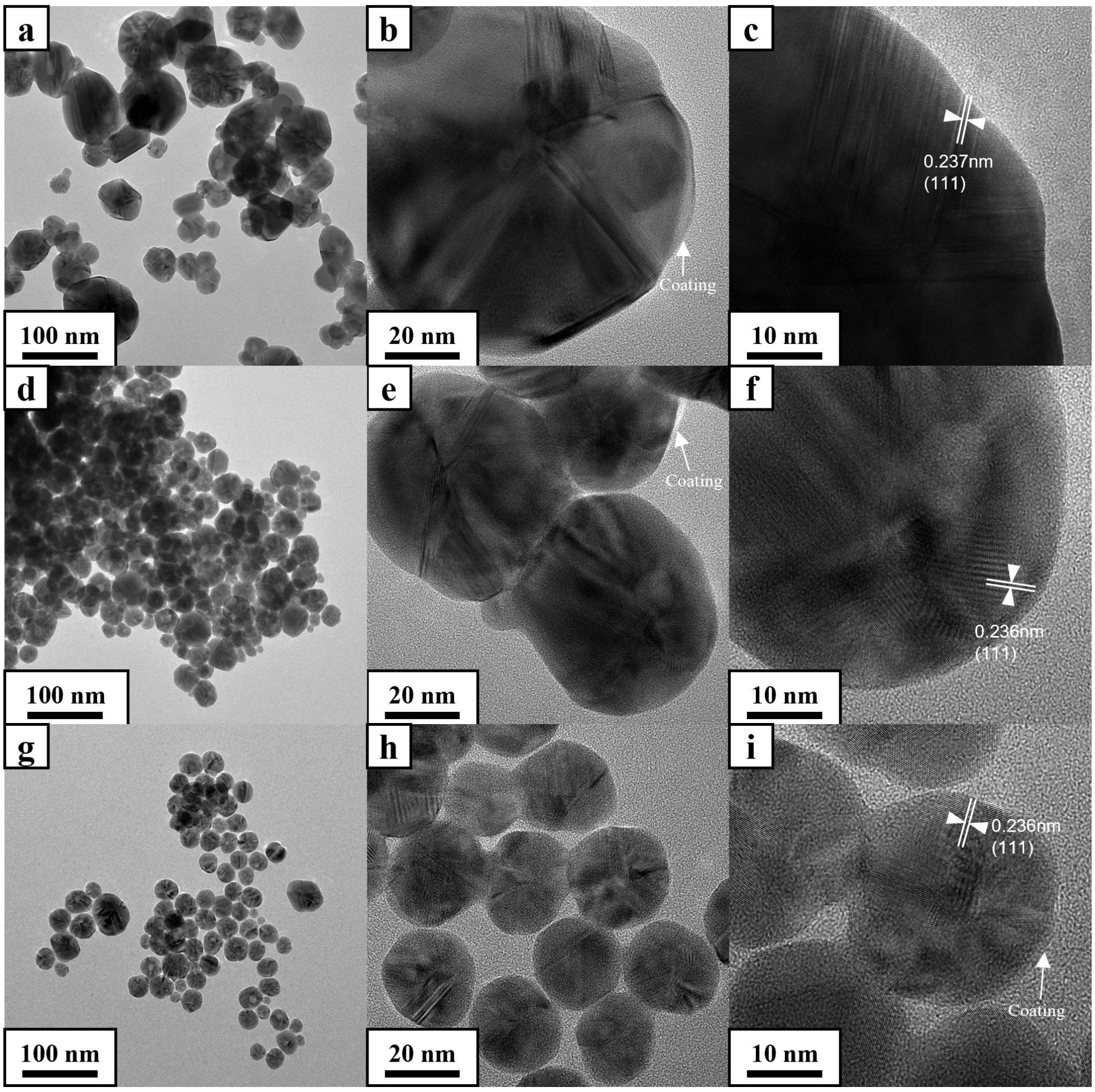

Figure 12 TEM images of the Ag nanoparticles
(a-c) A2, (d-f) B2, (g-i) C2.

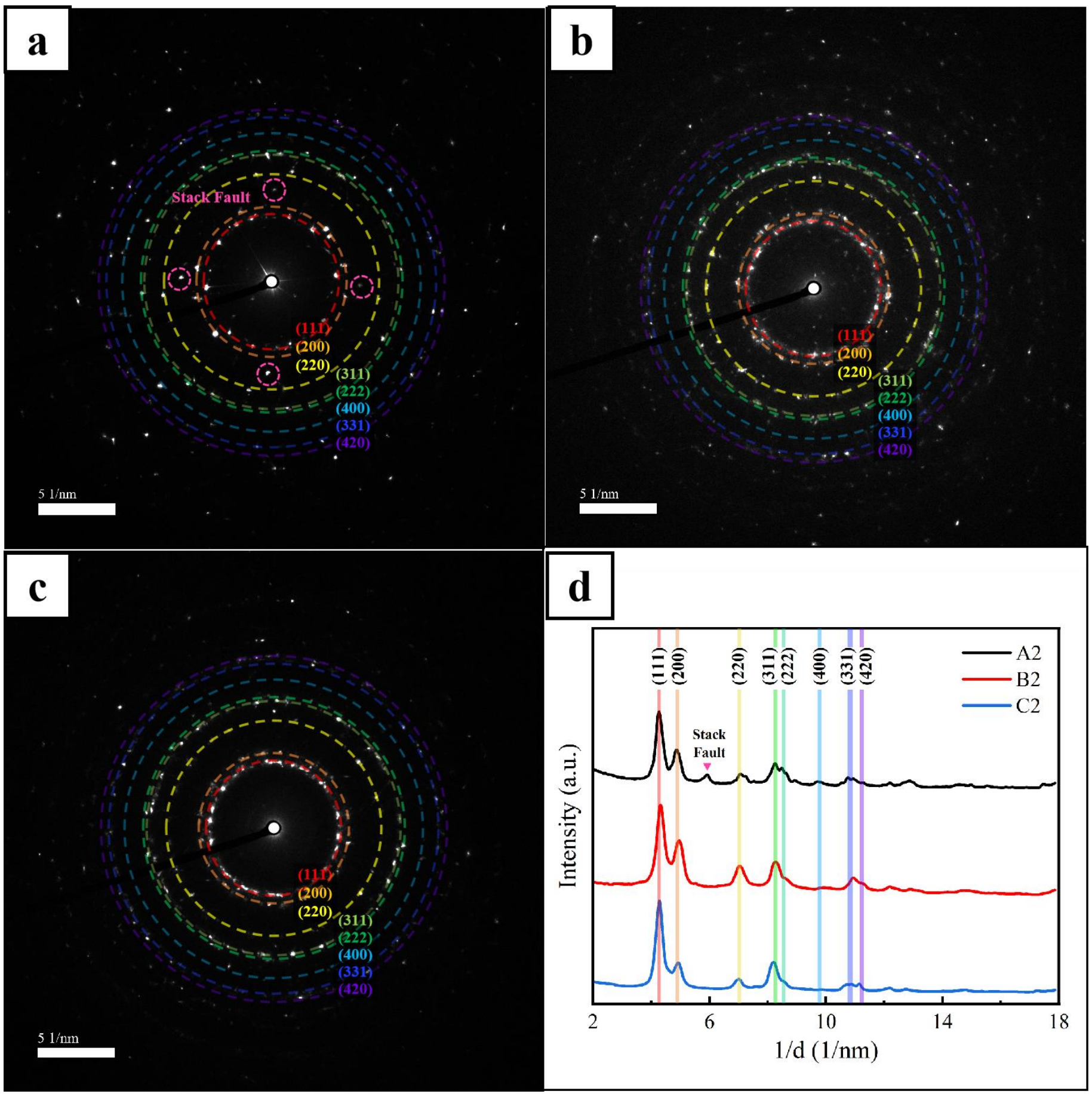

Figure 13 SAED patterns of the Ag nanoparticles

(a) A2, (b) B2, (c) C2, (d) Radial distribution functions of Group 2.

Based on the above synthesized particles, the printing electronic film paste and conductive film were prepared for Group 2. Samples A2 and B2 showed good printing quality, while sample C2 was agglomerated before printing, resulting in poor printing quality and low adhesion. After sintering, due to the large contraction rate of the silver film, there was a phenomenon of partial detachment, as shown in Figure 14. And the reason for the agglomeration of sample C2 was the process of replacing the solvent with vacuum. After printing, due to the LSPR effect (Localized Surface Plasmon Resonance) of the Ag nanoparticles, the films exhibited different colors. And the UV-Vis spectra can also explain the colors of Ag nanoparticles. According to the UV-Vis spectra, as the average particle size decreases, the highest absorption peak shows a slight blue shift. Sample A2 appeared tangerine due to its strong absorption of blue light and considerable absorption of green light as well. Sample B2 appeared bright yellow because it strongly absorbed blue-violet light, while there was an absorption valley in the yellow-green light region. Sample C2 appeared dusty blue because it strongly absorbed violet light and orange-yellow light, while there was an absorption valley in the blue-green light region, and the absorption rate in the entire visible light range was relatively high.

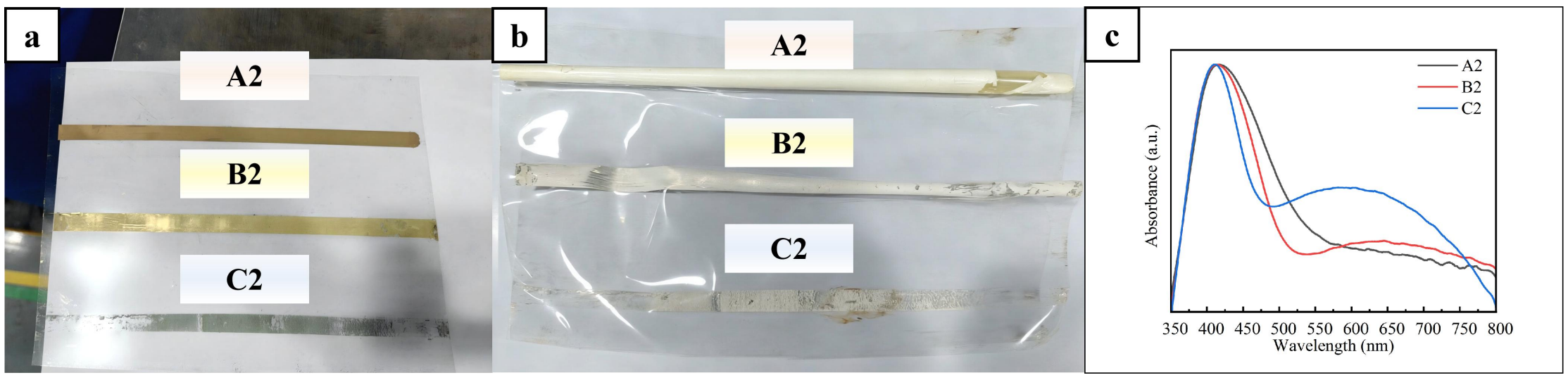

Figure 14 Pictures of printed silver thin films (a) before heating, (b) after heating at 200°C, (c) UV-Vis spectra of group 2 Ag nanoparticles.

Based on the printing paste, the STA was used for characterization. The results are shown in Figure 15. Paste of A2 has two high-intensity weight loss peaks (DTG peaks), located at 80˚C and 130˚C respectively. The former is caused by a small amount of ethanol remaining in the paste (about 1%-2%), while the latter is due to the large evaporation of the main solvent ethylene glycol butyl ether. Pastes of samples B2 and C2 both show one high-intensity and one low-intensity weight loss peaks, located at 130˚C and 170-230˚C respectively. The large evaporation of the main solvent ethylene glycol butyl ether corresponds to the high-intensity weight loss peak, while the desorption of a small amount of octanoic acid (intrinsic boiling point 239.7˚C) and decanoic acid (intrinsic boiling point 268.7˚C) corresponds to the low-intensity weight loss peak. It proves that a small amount of octanoic acid and decanoic acid were coated on Ag nanoparticles (about 0.5%-1%), while the residual amount of hexanoic acid was less than 0.2%. Overall, the enthalpy changes of the three paste groups are: one high-intensity and two low-intensity exothermic peaks, located at 180˚C, 100˚C and 220 - 250˚C respectively; and one low-intensity endothermic peak, located at 130˚C. The high-intensity exothermic peak at 180˚C corresponds to the intense sintering of nanoscale silver particles after the main solvent volatilization. The low-intensity exothermic peak at 100˚C corresponds to the sintering of a small part of nanoscale silver particles and paste of A2 has the strongest peak among three pastes, indicating there were more Ag nanoparticles sintering in sample A2 at 100˚C. The low-intensity exothermic peak at 220-250˚C might correspond to the sintering of Ag nanoparticles with complete desorption of carboxylic acids, the sintering of sub-micron Ag particles or the release of some surface energy. And the low-intensity endothermic peak at 130˚C corresponded to the main volatilization process of the main solvent, which was basically the same as the strongest weight loss peak.

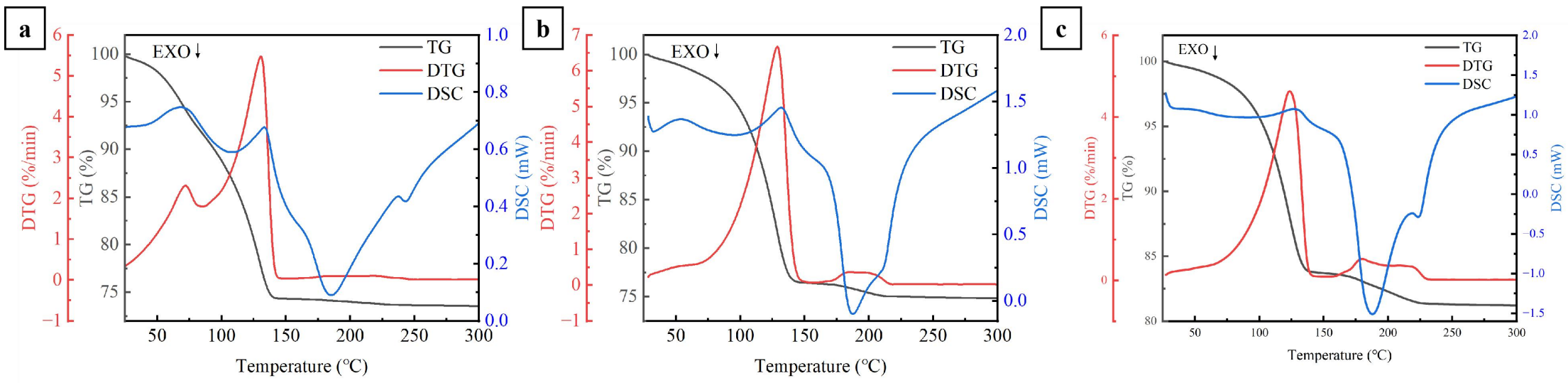

Figure 15 STA graphs (a) A2, (b) B2, (c) C2.

Then the film coated with slurry was placed in an oven at 60-200˚C for sintering and solidification. Figure 16 proves that with the sintering temperature increasing, the Ag nanoparticles followed a five-step process: particle aggregation → neck formation and growth → network and pore formation → pore isolation → grain coarsening. However, the corresponding temperatures for the same process varied among different groups. For example, sintering necks of sample A2 formed at 80˚C, but these of samples B2 and C2 at 100˚C. It indicated that a small portion of Ag nanoparticles in sample A2 had sintered at 80˚C, which could be corroborated with the results of STA. The reason is concluded that the coating of hexanoic acid was removed more cleanly compared to octanoic acid and decanoic acid, resulting in earlier formation of sintering necks in sample A2. The SEM images after sintering to 200˚C are shown in the Figure 17. The porosity was C2 (15.20%) > B2 (13.56%) > A2 (9.75%), indicating that the combination of large and small particles could improve the density to a certain extent. As shown in Figure 18(a), it proves that with the solvent evaporating and Ag nanoparticles sintering the thickness of films were decreasing constantly. Moreover, it could also be seen from Figure 18(b) that sample A2 shrank relatively gently (thickness change rate 38.46%), while samples B2 and C2 shrank relatively severely (thickness change rates 49.66% and 54.93% respectively).

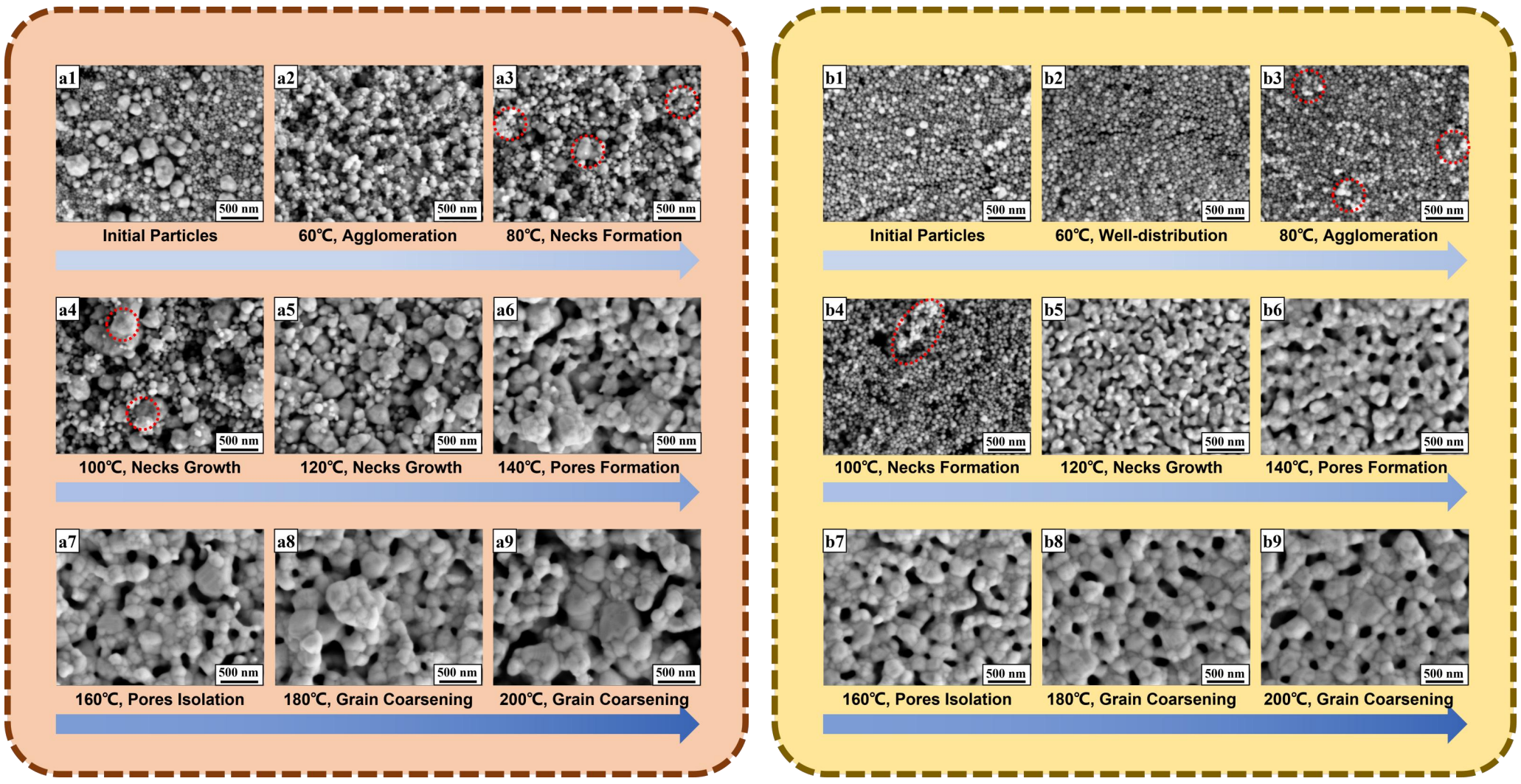

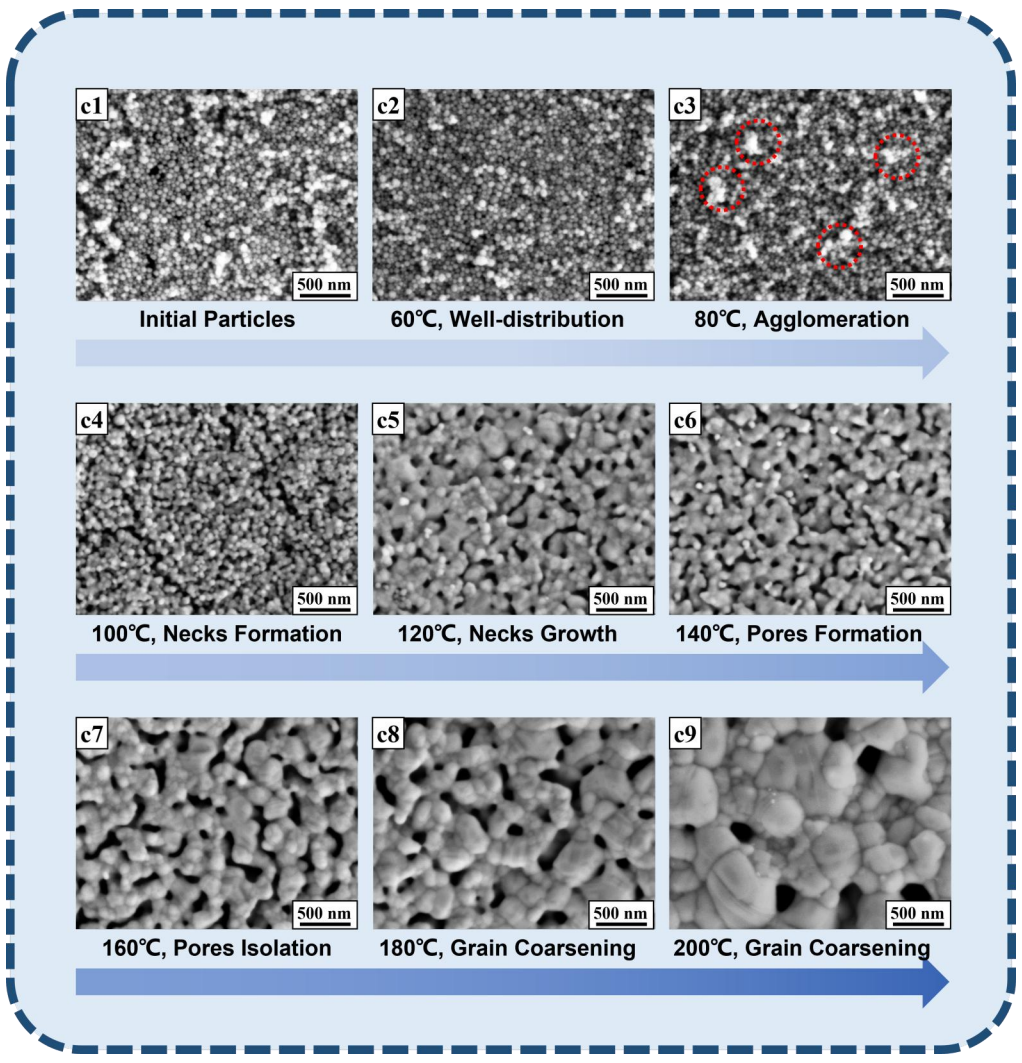

Figure 16 SEM images of silver thin films sintering, ranging from 60˚C to 200˚C at a gradient of 20˚C (a1-a9) A2, (b1-b9) B2, (c1-c9) C2.

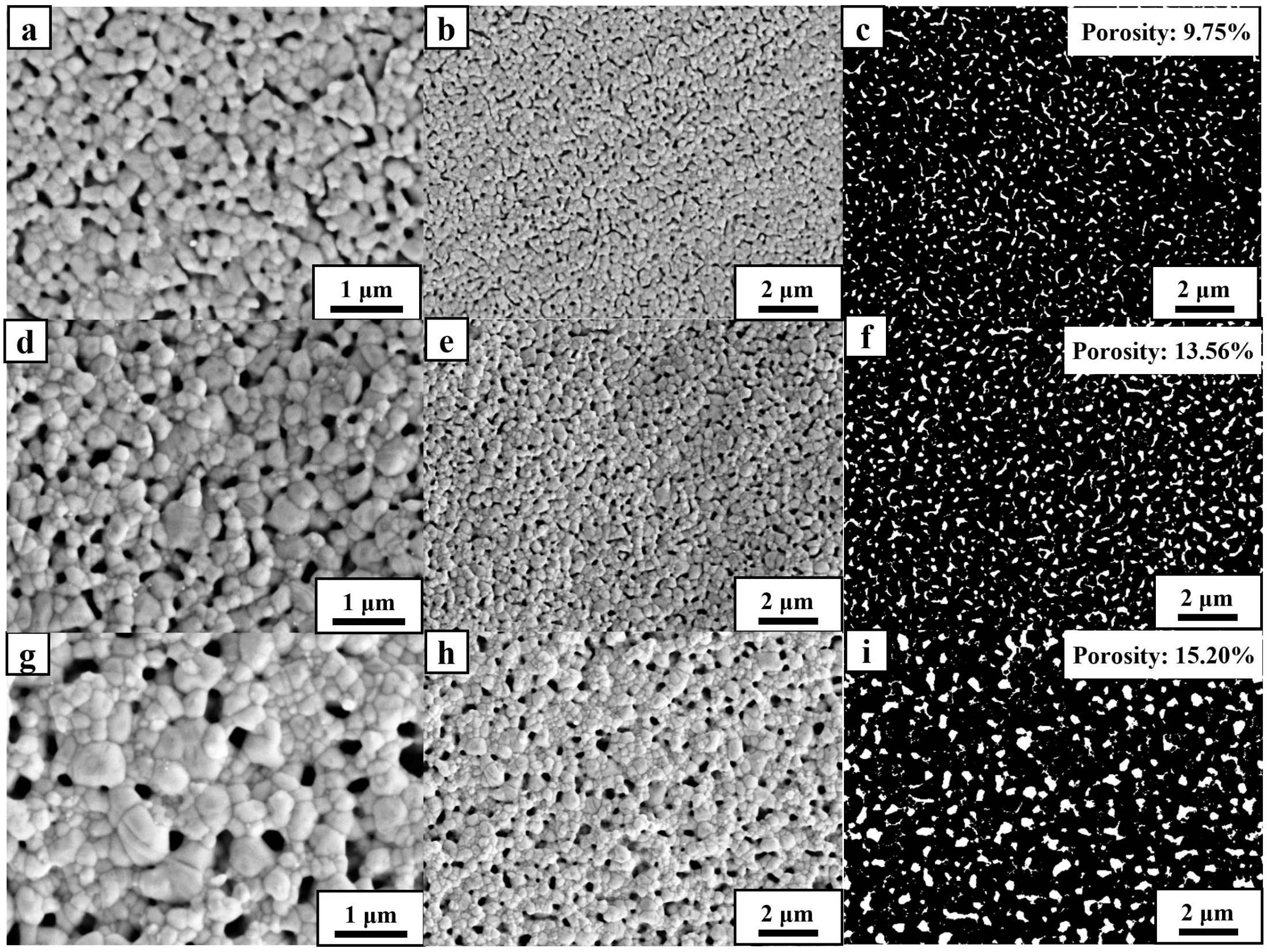

Figure 17 SEM images and porosity statistics of silver thin films sintering at 200˚C (a-c) A2, (d-f) B2, (g-i) C2.

With the baking temperature increasing, most of the volume resistivity showed a decreasing trend. However, the resistivity of samples A2 and B2 increased at 200˚C, which resulted from continuous shrinkage and interruption of some conductive pathways. And sample A2 achieved low volume resistivity 7.14 μΩ·cm at 140˚C. After baking at 200˚C, the resistivities of the three samples (A2, B2, C2) were 2.93, 4.44, and 10.67 in $\mu\Omega \cdot cm$, comparable to that of pure silver (volume resistivity 1.59 $\mu\Omega \cdot cm$ at 20˚C), with ultra-low processing temperature and excellent electrical conductivity. Thickness and resistivity of thin films, the corresponding nano-silver particles and sintering temperatures are shown in table S6. To demonstrate advantage of these carboxylate-coated Ag nanoparticles, the resistivity of samples A2, B2 and C2 in this study is benchmarked against low temperature sintered Ag nanoparticles reported in the literature and bulk pure silver, as shown in Figure 19 and table S7.[58–60] Sample A2 in this work can get relatively high conductivity and shows better electrical performance in the temperature range of 140~200˚C among samples both in this work and the literature, which has fully demonstrated the tremendous potential of carboxylate-coated Ag nanoparticles in the field of ultra-low temperature sintering.

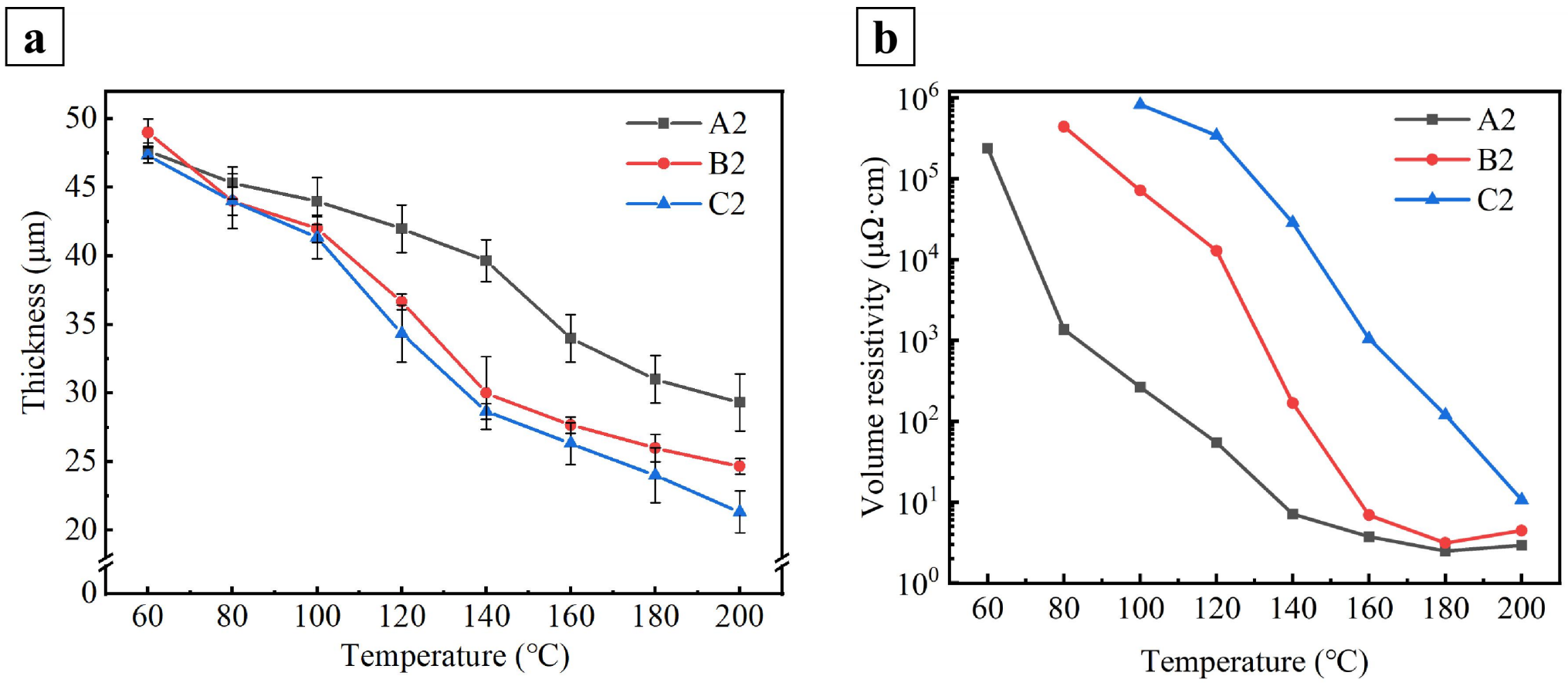

Figure 18 After baking at different temperature, (a) thickness, (b) volume resistivity of silver thin films

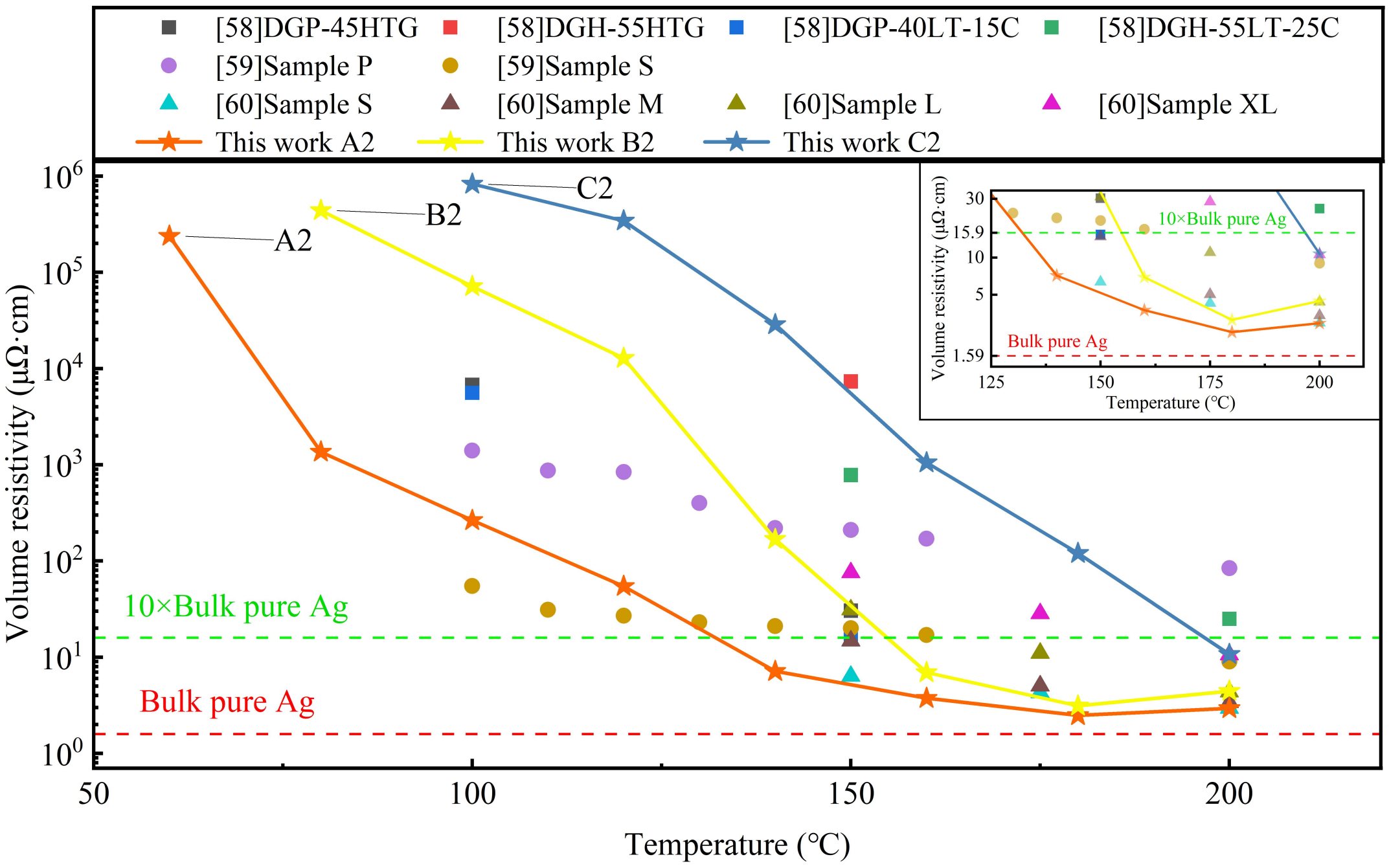

Figure 19, A comparison of eolume resistivity achieved by this work to those of other silver nanoparticle sintering in literature.[58–60]

# Conclusion

Ag nanoparticles with an average particle size ranging from 34.25 to 56.70 nm were synthesized using the hydrothermal reduction method. As the chain length of carboxylic acid groups increased, the growth of Ag nanoparticles was suppressed, resulting in a gradual decrease in particle size. Sample C3 failed to produce separable Ag nanoparticles effectively due to excessive steric hindrance from decanoic acid and triethanolamine. And results from FTIR and XPS illustrate the presence of the carboxylate surface coating layer, which protects Ag nanoparticles from agglomeration. Besides, the carboxyl groups are mainly present on the surface of the silver nanoparticles in a bidentate coordinated form. According to scanning electron microscopy (SEM) and transmission electron microscopy (TEM) images, particles in group A exhibit a spherical-like morphology with a bimodal size distribution: smaller particles show five-fold twinning structures, while larger ones consist of integrated multiple crystallites. In contrast, samples in group B, samples C1 and C2 display uniformly dispersed spherical-like nanoparticles. The structure of five-fold twinning indicates that the surface term of free energy plays a leading role in the growth of silver, and multiple twinned particles (MTP) are generated by five tetrahedral clusters in a co-vertex manner, rather than forming the typical face-centered cubic (FCC) regular octahedrons. Moreover, SAED analysis revealed that the synthesized spherical nanoparticles exhibited a distinct {111} crystal plane texture, which conforms to the minimum surface energy.

Subsequently, three well-dispersed samples named Group 2 were used to prepare printable pastes for ultra-low-temperature sintering. Sample A2 achieved a conductive film with a volume resistivity as low as 7.14 μΩ·cm at 140˚C. The volume resistivity of the conductive films generally decreased with increasing temperature; however, after 200˚C, the resistivity of both samples A2 and B2 increased. This was attributed to continuous shrinkage during Ag nanoparticle sintering, which caused film cracking and interrupted some conductive pathways. The reasons for the positive relationship between conductivity and particle size, and the negative relationship between conductivity and particle specific surface area, are as follows: 1. From the STA weight loss peaks at 170-230˚C, it can be seen that the residual amount of carboxylic acids in samples B2 and C2 is higher than in sample A2, which affected the electrical conductivity; 2. From the STA exothermic peaks at 100˚C and sintering SEM images at different temperatures, it can be seen that there is more Ag nanoparticle sintering in sample A2 at 100˚C, establishing a preliminary conductive network earlier than the other two samples; 3. From the printing quality, sample C2 had obvious agglomeration. Although sample C2 had the same extremely small high-activity nanoparticles (<20 nm) as sample A2, the agglomeration of sample C2 before baking had already released part of the sintering activity and formed a loose structure; 4. From porosity statistics and the process of thickness variation, sample C2 shrank most severely and the continuous conductive network was prone to being torn apart by high shrinkage rates, which led to higher porosity and was to the disadvantage of Ag nanoparticles sintering densification. Thus, the electrical conductivity presented A2 > B2 > C2, which is proportional to particles mean size.

Furthermore, the sintering behavior and evolution process of Ag nanoparticles during paste preparation were investigated. The sintering process was observed to follow five stages: 1. particle aggregation; 2. neck formation and growth; 3. network and pore formation; 4. pore isolation; 5. grain coarsening. Further analysis revealed that microstructural evolution is closely related to changes in macroscopic physical properties such as mass, heat flow, thickness, and volume resistivity. By comparing the SEM images and volume resistivity values that change with the sintering temperature, it can be observed that in the initial stage of sintering neck growth (< 120˚C), when no conductive network and pores have formed, the resistivity is extremely high (more than 1000 times that of bulk pure silver). After the formation of a conductive network and pores ($\leq 120^\circ$C), the logarithm of the resistivity shows a nearly linear correlation with the sintering temperature. This study contributes to the development of conductive films processable at ultra-low temperatures and provides deeper insights into the relationship between microstructure and macroscopic performance. Nevertheless, further research on adhesion and printing quality is to be probed into, which are crucial for the processing and reliability of flexible thin film and electronic devices.

This work was supported by Shenzhen Science and Technology Program (ZDCY20250901111901002) and National Key Laboratory of Aerospace Flight Technology (11800855290).

# Citation